\documentclass[letterpaper]{article} 
\usepackage{aaai2027}  
\usepackage[hyphens]{url}  
\usepackage{graphicx} 
\usepackage{natbib}  
\usepackage{caption} 
\usepackage{algorithm}
\usepackage[noEnd=false,indLines=true]{algpseudocodex}
\algrenewcommand\algorithmicrequire{\textbf{Input:}}
\algrenewcommand\algorithmicensure{\textbf{Output:}}

\usepackage{newfloat}
\usepackage{listings}
\DeclareCaptionStyle{ruled}{labelfont=normalfont,labelsep=colon,strut=off} 
\floatstyle{ruled}
\newfloat{listing}{tb}{lst}{}
\floatname{listing}{Listing}

\usepackage{booktabs}

\usepackage{amsmath}
\usepackage{amssymb}
\usepackage{bm}

\title{LLM-Enhanced Multi-Hypergraph Diffusion Network for API Recommendation}
\author{
    Haobing Liu\textsuperscript{\rm 1},
    Haishuo Han\textsuperscript{\rm 1},
    Yanmin Zhu\textsuperscript{\rm 2},\\
    Yanwei Yu\textsuperscript{\rm 1}\corresponding,
    Ruobing Jiang\textsuperscript{\rm 1},
    Nannan Xu\textsuperscript{\rm 1}
}
\affiliations{
    \textsuperscript{\rm 1}Ocean University of China, Qingdao, China\\
    \textsuperscript{\rm 2}Shanghai Jiao Tong University, Shanghai, China\\
    haobingliu@ouc.edu.cn, haishuohan@stu.ouc.edu.cn, yzhu@sjtu.edu.cn,\\
    yuyanwei@ouc.edu.cn, jrb@ouc.edu.cn, xnn@ouc.edu.cn
}

\begin{document}

\maketitle

\begin{abstract}
Web API recommendation aims to identify APIs that satisfy mashup requirements, thereby improving service discovery and composition efficiency. However, achieving accurate API recommendation still faces three main limitations: a semantic gap exists between the outputs of LLMs and the inputs of recommenders; substitutable and complementary relationships are generally not jointly modeled; and repeated message passing may accumulate noisy information (e.g., from description errors and inconsistent terminology) and reduce representation quality. To address these limitations, we propose LeadRec, an LLM-enhanced multi-hypergraph diffusion network. Specifically, an LLM-enhanced vector-quantized representation generation module transforms the representations output by the LLM into recommendation-oriented representations. A multi-view contrastive hypergraph convolution module jointly models high-order substitutable and complementary relationships and aligns different views through contrastive learning. A diffusion refinement module further improves the robustness of API representations to noise perturbations before recommendation. Extensive experiments on the real-world ProgrammableWeb dataset demonstrate that our method outperforms all compared methods.
\end{abstract}


\section{Introduction}

With the rapid development of service-oriented architecture~\cite{SOA_definition} and cloud computing technologies, network services have increased dramatically~\cite{SOA2API}, and combining multiple Web APIs into functional mashups has become a mainstream paradigm for improving software development efficiency. However, the rapid growth of online APIs poses a severe information overload problem, with platforms such as ProgrammableWeb hosting over 24,000 APIs~\cite{ProgrammableWeb_24000}. Manually evaluating and selecting appropriate services is therefore difficult, making efficient API recommendation crucial for discovering compatible API combinations and promoting the prosperity of the API community.

Recent Web API recommendation methods can generally be categorized into graph-based, LLM-based, and hybrid methods. Graph-based methods mainly include graph neural networks (GNNs)~\cite{DySR} and hypergraph neural networks (HGNNs)~\cite{MRHN,R2API,CVH-REC}. GNNs typically model historical interactions between mashups and APIs through bipartite graphs. To model high-order interactions, researchers construct hypergraphs in which each hyperedge connects multiple nodes. LLM-based methods~\cite{WAR} introduce a new paradigm for Web API recommendation by leveraging powerful semantic understanding and reasoning capabilities to extract semantics from functional descriptions. More recently, hybrid methods such as LACL~\cite{LACL} combine LLM-enhanced semantics with graph-based collaborative modeling. However, existing methods generally model either substitutable or complementary relationships, without jointly considering both.

Achieving accurate API recommendation still faces three major challenges. 
\textit{Firstly}, LLMs used for Web API recommendation are generally pretrained on broad corpora and typically produce high-dimensional representations. Consequently, a significant semantic gap exists between the outputs of LLMs and the inputs of recommenders. Most existing methods~\cite{MTCCM, WAR} do not bridge this semantic gap. Therefore, the first challenge is \textit{how to transform representations generated by LLMs into a compact and discriminative semantic space tailored to API recommendation.}

\textit{Secondly}, Web API ecosystems involve substitutable relationships driven by feature similarities (e.g., alternative map APIs) as well as complementary relationships arising from functional co-occurrences (e.g., map and weather forecast APIs within a travel ecosystem). These two types of relationships reflect distinct service dependencies and require different structural perspectives for modeling. However, existing methods~\cite{JMF-SS, AdaFlow} ignore jointly modeling substitutable and complementary relationships. Therefore, the second challenge is \textit{how to simultaneously model substitutable and complementary service relationships for API representation learning.}

\textit{Thirdly}, when graph representation learning is conducted in complex networks, multi-layer convolutions may aggregate and accumulate noise. Such noise may arise from inaccurate semantic similarities caused by description errors and inconsistent terminology, as well as noisy 
historical invocation relations. Existing methods~\cite{MRHN, CVH-REC} generally lack explicit mechanisms for improving robustness to noise perturbations. Therefore, the third challenge is \textit{how to mitigate the impact of noise perturbations on recommendation performance.}

To address these challenges, we propose an \underline{L}LM-\underline{e}nhanced multi-hypergr\underline{a}ph \underline{d}iffusion network for API recommendation (LeadRec in short). \textit{First}, we transform the representations output by the LLM into recommendation-oriented representations through projection and vector quantization to bridge the semantic gap. \textit{Second}, we construct substitute and complementary hypergraphs and maximize mutual information across different views to simultaneously model substitutable and complementary relationships. \textit{Third}, we iteratively perform forward noise addition and reverse denoising to improve the robustness of API representations to noise perturbations.

The main contributions are summarized as follows:
\begin{itemize}
\item We propose an LLM-enhanced vector-quantized representation generation module that bridges the semantic gap between the outputs of LLMs and the inputs of recommenders and enhances feature discriminability.
\item We design a multi-view contrastive hypergraph convolution module to simultaneously model substitutable and complementary relationships, effectively capturing high-order collaborative signals.
\item We present a diffusion refinement module that improves the robustness of API representations to noise perturbations through forward diffusion and reverse denoising.
\end{itemize}

\section{Related Work}
\subsection{Web API Recommendation}
Traditional Web API recommendation methods mainly rely on text, QoS attributes, and collaborative filtering. WT-LDA~\cite{WT-LDA} incorporates user tags into topic modeling for API clustering, WSRec~\cite{WSRec} combines user- and item-based collaborative filtering, and JMF-SS~\cite{JMF-SS} integrates BERT-based semantics into joint matrix factorization to alleviate data sparsity.

Recent methods employ deep representation learning~\cite{LiuZWDYT23} to improve semantic and structural modeling. FC-LSTM~\cite{FC-LSTM} and WARBERT~\cite{WARBERT} align mashup requirements with API functions through attention and feature fusion, whereas DySR~\cite{DySR} and MTAR~\cite{MTAR} model dynamic or long-range service dependencies using graph-based architectures.

HGNN-based methods further capture high-order service relationships. MRHN~\cite{MRHN} constructs motif-based multi-channel hypergraphs, R2API~\cite{R2API} integrates semantic information into homogeneous hypergraphs, and CVH-REC~\cite{CVH-REC} performs cross-view hypergraph learning using interaction and tag information. Unlike these methods, LeadRec explicitly distinguishes and jointly models high-order substitutable and complementary service relationships.

\subsection{LLMs in Recommendation}

The semantic understanding capabilities of LLMs have promoted their application in recommendation systems, which can be categorized into three paradigms~\cite{LLM_survey}. 

First, LLMs can generate representations for downstream recommendation models. Representative methods such as SAID~\cite{SAID}, LLMEmb~\cite{Llmemb}, and LLMInit~\cite{Llminit} leverage LLM-derived representations to improve semantic alignment, collaborative adaptation, and representation initialization, respectively. Second, LLMs can generate tokens to enhance downstream recommendation. For example, KAR~\cite{KAR}, MINT~\cite{MINT}, and DUET~\cite{DUET} generate preference descriptions, augmented queries, and aligned user-item profiles, respectively. Third, LLMs can directly function as recommenders by integrating recommendation signals into their generation or reasoning processes. CoLLM~\cite{Collm}, ThinkRec~\cite{ThinkRec}, and MLLM4Rec~\cite{Mllm4rec} enhance LLM-based recommendation through collaborative signals, reasoning guidance, and multimodal prompts, respectively. LeadRec belongs to the first paradigm but differs from existing methods by transforming LLM representations into a compact recommendation-oriented space and learning discrete semantic prototypes for APIs.

\section{Methodology}

\begin{figure*}[t]
    \centering
    \hspace{0mm}
    \includegraphics[scale=0.72]{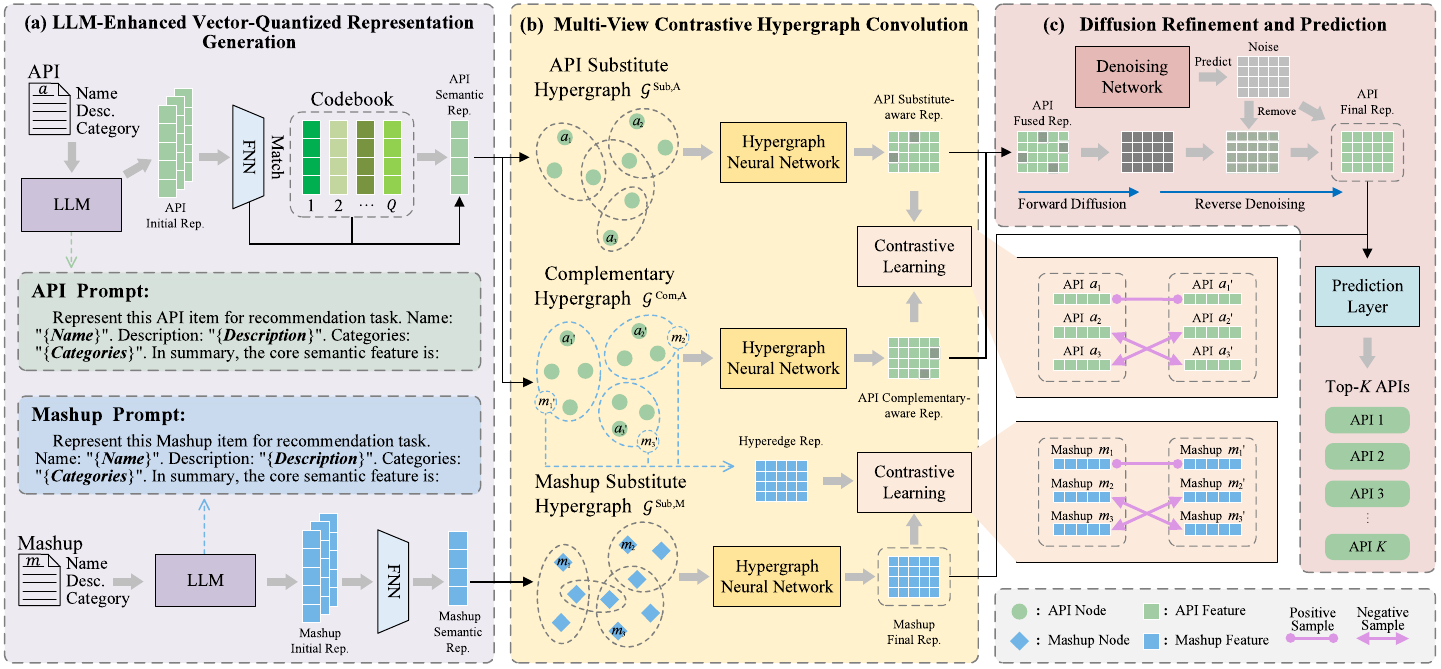} 
    \caption{The structure of LeadRec, including (a) LLM-Enhanced Vector-Quantized Representation Generation, (b) Multi-View Contrastive Hypergraph Convolution, and (c) Diffusion Refinement and Prediction.} 
    \label{model}
\end{figure*}

\subsection{Problem Formulation}
Let $\mathcal{M}=\{m_1,m_2,\ldots,m_k\}$ and
$\mathcal{A}=\{a_1,a_2,\ldots,a_n\}$ denote the mashup and
API sets, respectively. Each mashup $m_j=\{n_j,c_j,d_j\}$ is
characterized by its name, category, and description,
while each API $a_i=\{n_i,c_i,d_i\}$ is described by
its name, category, and description.

\noindent\textbf{Input.}
The input consists of the mashup set $\mathcal{M}$, the API set
$\mathcal{A}$, and the historical mashup-API invocation matrix
$\bm{R}\in\{0,1\}^{|\mathcal{M}|\times|\mathcal{A}|}$, where
$R_{ji}=1$ indicates that mashup $m_j$ invokes API $a_i$, and
$R_{ji}=0$ otherwise. $\bm{R}$ contains only training interactions.

\noindent\textbf{Output.}
The objective is to estimate the matching score $\hat{y}_{ji}$
between each mashup $m_j$ and candidate API $a_i$. Based on the
estimated scores, the candidate APIs are ranked in descending order
for each mashup, and the resulting ranked list is returned as the
recommendation output.

\subsection{Overview}
Figure~\ref{model} illustrates LeadRec, which consists
of three modules. First, the LLM-enhanced vector-quantized representation generation module projects LLM representations into a
compact recommendation space and quantizes API representations
with a learnable codebook. Second, the multi-view contrastive hypergraph convolution module models substitutable and complementary relationships and aligns the different views through contrastive learning. Finally, the diffusion refinement module improves the robustness of API representations to noise perturbations before prediction.

\subsection{LLM-Enhanced Vector-Quantized Representation Generation}

To transform LLM representations into a compact and discriminative semantic space tailored to API recommendation, we first project them into a low-dimensional recommendation space and then learn discrete semantic prototypes for APIs, as shown in Figure~\ref{model}(a).

\subsubsection{LLM-based Initial Representation}

Based on the metadata of each mashup $m_j\in\mathcal{M}$ and
API $a_i\in\mathcal{A}$, we construct task-oriented prompts:
\begin{equation}
p_j^\mathrm{M}=\Phi_\mathrm{M}(m_j), \qquad
p_i^\mathrm{A}=\Phi_\mathrm{A}(a_i),
\end{equation}
where $\Phi_\mathrm{M}$ and $\Phi_\mathrm{A}$ are the prompt construction functions for mashups and APIs, respectively, with the prompts shown in Figure~\ref{model}(a).

The prompts guide the LLM to focus on service functions, user requirements, and potential mashup-API compatibility. We extract the last valid token from the final hidden layer:
\begin{equation}
\hat{\bm{s}}_j^\mathrm{M}=\operatorname{LLM}(p_j^\mathrm{M}), \qquad
\hat{\bm{s}}_i^\mathrm{A}=\operatorname{LLM}(p_i^\mathrm{A}),
\end{equation}
where $\hat{\bm{s}}_j^\mathrm{M},\hat{\bm{s}}_i^\mathrm{A}\in\mathbb{R}^{d_{\mathrm{LLM}}}$, and $d_{\mathrm{LLM}}$ is the hidden dimension of the LLM.
During training, the LLM is kept frozen.

Representations generated by LLM often exhibit anisotropy~\cite{anisotropy}, which may affect similarity calculation and representation learning. We therefore perform global mean centering over all the representations:
\begin{equation}
\begin{gathered}
\bm{\mu}
=
\frac{1}{|\mathcal{M}|+|\mathcal{A}|}
\left(
\sum_{j=1}^{|\mathcal{M}|}\hat{\bm{s}}_j^\mathrm{M}
+
\sum_{i=1}^{|\mathcal{A}|}\hat{\bm{s}}_i^\mathrm{A}
\right), \\
{\bm{s}}_j^\mathrm{M}=\hat{\bm{s}}_j^\mathrm{M}-\bm{\mu}, \qquad
{\bm{s}}_i^\mathrm{A}=\hat{\bm{s}}_i^\mathrm{A}-\bm{\mu},
\end{gathered}
\label{eq3}
\end{equation}
where $\bm{s}_j^\mathrm{M}$ and $\bm{s}_i^\mathrm{A}$ denote the mashup and API initial representations, respectively.

\subsubsection{API-oriented Vector Quantization}

After mean centering, we project the representations into a lower-dimensional recommendation space to extract recommendation-oriented signals:
\begin{equation}
\bm{e}_j^\mathrm{M}=g_\mathrm{M}({\bm{s}}_j^\mathrm{M}), \qquad
\hat{\bm{e}}_i^\mathrm{A}=g_\mathrm{A}({\bm{s}}_i^\mathrm{A}),
\end{equation}
where $g_\mathrm{M}$ and $g_\mathrm{A}$ are two-layer feedforward neural networks, and $\bm{e}_j^\mathrm{M},\hat{\bm{e}}_i^\mathrm{A}\in\mathbb{R}^{d}$.

Although projection reduces dimensionality, API representations may still be affected by noisy and inconsistent descriptions. We therefore use vector quantization to extract shared discrete semantic prototypes and obtain more robust representations. 

Let $\mathcal{B}=\{\bm{b}_1,\bm{b}_2,\cdots,\bm{b}_Q\}$ denote a learnable API codebook, where $\bm{b}_q\in\mathbb{R}^{d}$ is the $q$-th codeword and $Q$ is the codebook size. For $\hat{\bm{e}}_i^\mathrm{A}$, the nearest codeword index is obtained by:
\begin{equation}
\kappa(i)
=
\operatorname*{arg\,min}_{q\in\{1,2,\cdots,Q\}}
\left\|\hat{\bm{e}}_i^\mathrm{A}-\bm{b}_q\right\|_2^2.
\end{equation}

The corresponding API quantized representation is $\bm{q}_i^\mathrm{A}=\bm{b}_{\kappa(i)}$. Since nearest-neighbor assignment is non-differentiable, we adopt the straight-through estimator~\cite{STE}:
\begin{equation}
\tilde{\bm{q}}_i^\mathrm{A}
=
\hat{\bm{e}}_i^\mathrm{A}
+
\operatorname{sg}(\bm{q}_i^\mathrm{A}-\hat{\bm{e}}_i^\mathrm{A}),
\end{equation}
where $\operatorname{sg}$ denotes the stop-gradient operation.

The API semantic representation combines the API projected representation and the  API quantized representation:
\begin{equation}
\bm{e}^\mathrm{A}_{i}
=
\hat{\bm{e}}_i^\mathrm{A}
+
\rho_\mathrm{A}\tilde{\bm{q}}_i^\mathrm{A},
\end{equation}
where $\rho_\mathrm{A}$ is a learnable parameter controlling the contribution of the API quantized representation.

The vector quantization loss is calculated only over API representations:
\begin{equation}
\scalebox{0.83}{$
\mathcal{L}_{\mathrm{VQ}}
=
\frac{1}{|\mathcal{A}|}
\sum_{i=1}^{|\mathcal{A}|}
\bigg(
\|\operatorname{sg}(\hat{\bm{e}}_i^\mathrm{A})-\bm{q}_i^\mathrm{A}\|_2^2 
+
\lambda_{\mathrm{com}}
\|\hat{\bm{e}}_i^\mathrm{A}-\operatorname{sg}(\bm{q}_i^\mathrm{A})\|_2^2
\bigg),
$}
\end{equation}
where $\lambda_{\mathrm{com}}$ is the commitment coefficient.
The first term updates the codebook, while the second
encourages each API projected representation to remain close
to its selected codeword.

Finally, the mashup and API semantic representation matrices are defined as:
\begin{equation}
\begin{aligned}
\bm{E}^\mathrm{M}
&=
[\bm{e}^\mathrm{M}_{1},\bm{e}^\mathrm{M}_{2},\cdots,\bm{e}^\mathrm{M}_{k}]^\top
\in\mathbb{R}^{|\mathcal{M}|\times d},
\\
\bm{E}^\mathrm{A}
&=
[\bm{e}^\mathrm{A}_{1},\bm{e}^\mathrm{A}_{2},\cdots,\bm{e}^\mathrm{A}_{n}]^\top
\in\mathbb{R}^{|\mathcal{A}|\times d}.
\end{aligned}
\label{eq9}
\end{equation}

\subsection{Multi-View Contrastive Hypergraph Convolution}

To jointly model high-order substitutable and complementary service relationships, we first construct an API substitute hypergraph, a mashup substitute hypergraph, and a complementary hypergraph, and then align their relational views through contrastive learning, as shown in Figure~\ref{model}(b).

\subsubsection{Hypergraph Construction}
A hypergraph $\mathcal{G}$ allows each hyperedge to connect multiple vertices and is represented by an incidence matrix $\bm{H}$. The two substitute hypergraphs are constructed from the 
initial representations
$\{{\bm{s}}_i^{\mathrm{A}}\}_{i=1}^{|\mathcal{A}|}$ and
$\{{\bm{s}}_j^{\mathrm{M}}\}_{j=1}^{|\mathcal{M}|}$
defined in
Eq.~\eqref{eq3}, before projection and
vector quantization. Since projected and quantized representations are trainable, using them may cause similarities and hypergraph topologies to change during training. 

The cosine similarities between API $a_i$ and API $a_r$, and between mashup $m_j$ and mashup $m_l$, are calculated as:
\begin{equation}\scalebox{0.98}{$
\begin{aligned}
s_{ir}^\mathrm{Sub,A}
=
\frac{
({\bm{s}}_i^\mathrm{A})^{\top}{\bm{s}}_r^\mathrm{A}
}{
\|{\bm{s}}_i^\mathrm{A}\|_2\|{\bm{s}}_r^\mathrm{A}\|_2
},\quad
s_{jl}^\mathrm{Sub,M}
=
\frac{
({\bm{s}}_j^\mathrm{M})^{\top}{\bm{s}}_l^\mathrm{M}
}{
\|{\bm{s}}_j^\mathrm{M}\|_2\|{\bm{s}}_l^\mathrm{M}\|_2
}.
\end{aligned}
$}\end{equation}

Based on these similarities, we construct the substitute hyperedges
$e_i^\mathrm{Sub,A}=\{a_r\mid s_{ir}^\mathrm{Sub,A}>\delta_\mathrm{A}\}$ and
$e_j^\mathrm{Sub,M}=\{m_l\mid s_{jl}^\mathrm{Sub,M}>\delta_\mathrm{M}\}$ for each API $a_i$ and mashup $m_j$, where $\delta_\mathrm{A}$ and $\delta_\mathrm{M}$ are the corresponding similarity thresholds. Their incidence matrices are:
\begin{equation}\scalebox{0.81}{$
\begin{aligned}
{H}_{ri}^\mathrm{Sub,A}
=
\begin{cases}
1, & a_r\in e_i^\mathrm{Sub,A},\\
0, & a_r\notin e_i^\mathrm{Sub,A},
\end{cases} \quad
{H}_{lj}^\mathrm{Sub,M}
=
\begin{cases}
1, & m_l\in e_j^\mathrm{Sub,M},\\
0, & m_l\notin e_j^\mathrm{Sub,M},
\end{cases}
\end{aligned}
$}\end{equation}
where
$\bm{H}^\mathrm{Sub,A}\in\{0,1\}^{|\mathcal{A}|\times|\mathcal{A}|}$ and
$\bm{H}^\mathrm{Sub,M}\in\{0,1\}^{|\mathcal{M}|\times|\mathcal{M}|}$.
Each hyperedge contains its center node, and the two
hypergraphs capture substitutable relationships among APIs
and mashups, respectively.

The complementary hypergraph is constructed from historical mashup-API invocation records, where APIs are vertices and mashups are hyperedges. Its incidence matrix is defined as:
\begin{equation}
{H}_{ij}^\mathrm{Com,A}
=
\begin{cases}
1, & R_{ji}=1,\\
0, & R_{ji}=0,
\end{cases}
\end{equation}
where
$\bm{H}^\mathrm{Com,A}\in\{0,1\}^{|\mathcal{A}|\times|\mathcal{M}|}$ and
$\bm{R}\in\{0,1\}^{|\mathcal{M}|\times|\mathcal{A}|}$
is the interaction matrix. Thus, APIs invoked by the same mashup are connected through a hyperedge, capturing high-order complementary relationships in service composition. Division-by-zero safeguards are applied to zero-degree vertices and empty hyperedges, while empty hyperedges are excluded from the mashup-side contrastive loss.

For an incidence matrix $\bm{H}$, let $\bm{D}_\mathrm{v}$ and $\bm{D}_\mathrm{e}$ denote the vertex and hyperedge degree matrices, respectively. The normalized propagation matrix is:
\begin{equation}
\bm{G}
=
\bm{D}_\mathrm{v}^{-1}
\bm{H}
\bm{D}_\mathrm{e}^{-1}
\bm{H}^{\top}.
\end{equation}

Accordingly, the propagation matrices of the API substitute hypergraph, mashup substitute hypergraph, and complementary hypergraph are denoted as $\bm{G}^\mathrm{Sub,A}$, $\bm{G}^\mathrm{Sub,M}$, and $\bm{G}^\mathrm{Com,A}$, respectively.

\subsubsection{Hypergraph Convolution}

Using the semantic representation matrices defined in
Eq.~\eqref{eq9}, we first initialize the three hypergraph convolution branches as:
\begin{equation}\scalebox{0.95}{$
\bm{U}_{(0)}^\mathrm{Sub,A}=\bm{E}^\mathrm{A},\quad
\bm{U}_{(0)}^\mathrm{Sub,M}=\bm{E}^\mathrm{M},\quad
\bm{U}_{(0)}^\mathrm{Com,A}=\bm{E}^\mathrm{A}.
$}\end{equation}

We then perform layer-wise propagation as follows:
\begin{equation}\scalebox{0.95}{$
\begin{aligned}
\bm{U}_{(\ell+1)}^\mathrm{Sub,A}
&=
\sigma\left(
\bm{G}^\mathrm{Sub,A}\bm{U}_{(\ell)}^\mathrm{Sub,A}\bm{W}_{(\ell)}^\mathrm{Sub,A}
+
\bm{\eta}_{(\ell)}^\mathrm{Sub,A}
\right),\\
\bm{U}_{(\ell+1)}^\mathrm{Sub,M}
&=
\sigma\left(
\bm{G}^\mathrm{Sub,M}\bm{U}_{(\ell)}^\mathrm{Sub,M}\bm{W}_{(\ell)}^\mathrm{Sub,M}
+
\bm{\eta}_{(\ell)}^\mathrm{Sub,M}
\right),\\
\bm{U}_{(\ell+1)}^\mathrm{Com,A}
&=
\sigma\left(
\bm{G}^\mathrm{Com,A}\bm{U}_{(\ell)}^\mathrm{Com,A}\bm{W}_{(\ell)}^\mathrm{Com,A}
+
\bm{\eta}_{(\ell)}^\mathrm{Com,A}
\right),
\end{aligned}
$}\end{equation}
where $\ell$ is the layer index, $\bm{W}_{(\ell)}^\mathrm{Sub,A}$,
$\bm{W}_{(\ell)}^\mathrm{Sub,M}$, and $\bm{W}_{(\ell)}^\mathrm{Com,A}$ are learnable weight matrices,
$\bm{\eta}_{(\ell)}^\mathrm{Sub,A}$,
$\bm{\eta}_{(\ell)}^\mathrm{Sub,M}$, and
$\bm{\eta}_{(\ell)}^\mathrm{Com,A}$ are learnable bias terms, and
$\sigma$ denotes the ReLU activation function.

To preserve both initial semantics and high-order relational information, the representations from all layers are averaged:
\begin{equation}\scalebox{0.72}{$
\left(
\bm{E}^\mathrm{Sub,A},
\bm{E}^\mathrm{Fin,M},
\bm{E}^\mathrm{Com,A}
\right)
=
\frac{1}{L+1}
\sum_{\ell=0}^{L}
\left(
\bm{U}_{(\ell)}^\mathrm{Sub,A},
\bm{U}_{(\ell)}^\mathrm{Sub,M},
\bm{U}_{(\ell)}^\mathrm{Com,A}
\right), 
$}\end{equation}
where $L$ is the number of hypergraph convolution layers.
Here,
$\bm{E}^\mathrm{Sub,A}\in\mathbb{R}^{|\mathcal{A}|\times d}$,
$\bm{E}^\mathrm{Fin,M}\in\mathbb{R}^{|\mathcal{M}|\times d}$, and
$\bm{E}^\mathrm{Com,A}\in\mathbb{R}^{|\mathcal{A}|\times d}$
denote the API substitute-aware representation, mashup final representation, and API complementary-aware representation, respectively.

Since each hyperedge in the complementary hypergraph corresponds to a mashup, the hyperedge-level representation at layer $\ell$ and the final hyperedge representation are calculated as:
\begin{equation}
\begin{aligned}
\bm{E}_{(\ell)}^\mathrm{H}
&=
(\bm{D}_\mathrm{e}^\mathrm{Com,A})^{-1}
(\bm{H}^\mathrm{Com,A})^{\top}
\bm{U}_{(\ell)}^\mathrm{Com,A},\\
\bm{E}^\mathrm{H}
&=
\frac{1}{L+1}
\sum_{\ell=0}^{L}
\bm{E}_{(\ell)}^\mathrm{H},
\end{aligned}
\end{equation}
where $\bm{D}_{\mathrm{e}}^{\mathrm{Com,A}}$ is the hyperedge degree matrix of the complementary hypergraph and $\bm{E}^{\mathrm{H}}\in\mathbb{R}^{|\mathcal{M}|\times d}$. Its $j$-th row $\bm{e}_j^{\mathrm{H}}$ represents the service composition pattern of mashup $m_j$.

We employ symmetric InfoNCE losses~\cite{InfoNCE} to align the API-side and mashup-side views. Given two views
$\mathcal{U}=\{\bm{u}_{b}\}_{b=1}^{B}$ and
$\mathcal{V}=\{\bm{v}_{b}\}_{b=1}^{B}$ in a mini-batch of $B$ instances, $(\bm{u}_{b},\bm{v}_{b})$ is a positive pair, while
$(\bm{u}_{b},\bm{v}_{r \neq b})$ is a negative pair. The InfoNCE loss is:
\begin{equation}
\scalebox{1}{$
\mathcal{I}(\mathcal{U},\mathcal{V})
=
-\frac{1}{B}
\sum_{b=1}^{B}
\log
\frac{
\exp(\operatorname{sim}(\bm{u}_b,\bm{v}_b)/\tau)
}{
\sum_{r=1}^{B}
\exp(\operatorname{sim}(\bm{u}_b,\bm{v}_r)/\tau)
},
$}
\end{equation}
where $\tau$ is the temperature parameter, and $\operatorname{sim}$ denotes cosine similarity.

The API-side and mashup-side contrastive losses are:
\begin{equation}
\scalebox{0.90}{$
\begin{aligned}
\mathcal{L}_{\mathrm{CL}}^\mathrm{M}
&=
\frac{1}{2}
\left[
\mathcal{I}(\bm{E}^\mathrm{H},\bm{E}^\mathrm{Fin,M})
+
\mathcal{I}(\bm{E}^\mathrm{Fin,M},\bm{E}^\mathrm{H})
\right],\\
\mathcal{L}_{\mathrm{CL}}^\mathrm{A}
&=
\frac{1}{2}
\left[
\mathcal{I}(\bm{E}^\mathrm{Com,A},\bm{E}^\mathrm{Sub,A})
+
\mathcal{I}(\bm{E}^\mathrm{Sub,A},\bm{E}^\mathrm{Com,A})
\right].
\end{aligned}
$}\end{equation}

The first objective aligns mashup requirement representations with their service composition patterns, while the second aligns API representations learned from the substitutable and complementary views.

Finally, the API complementary-aware representation and API substitute-aware representation are fused by addition:
\begin{equation}
\bm{E}^\mathrm{Fus,A}
=
\bm{E}^\mathrm{Com,A}
+
\bm{E}^\mathrm{Sub,A}.
\end{equation}

$\bm{E}^\mathrm{Fus,A}$ denotes the API fused representation and is fed into the diffusion refinement module, while the mashup final representation $\bm{E}^\mathrm{Fin,M}$ is used for subsequent recommendation.

\subsection{Diffusion Refinement and Prediction}

To improve the robustness of API representations to propagation noise, we first apply forward diffusion to the API fused representations and then perform reverse denoising~\cite{DDPM}, as shown in Figure~\ref{model}(c). Diffusion is applied only to APIs because they are the fundamental components of mashups, and refining API representations can also improve the quality of mashup representations. This design avoids an additional mashup-side diffusion process and reduces computational overhead.

\subsubsection{Diffusion Refinement}
We treat the API fused representation as the original latent representation: $\bm{X}_{0}=\bm{E}^\mathrm{Fus,A}$. For diffusion step $t\in\{1,2,\cdots,T\}$, let $\beta_t\in(0,1)$ denote the noise schedule, $\alpha_t=1-\beta_t$, and $\bar{\alpha}_t=\prod_{s=1}^{t}\alpha_s$. The forward diffusion process is:
\begin{equation}
\bm{X}_{t}
=
\sqrt{\bar{\alpha}_{t}}\bm{X}_{0}
+
\sqrt{1-\bar{\alpha}_{t}}\bm{\epsilon},
\end{equation}
where $\bm{\epsilon}\sim\mathcal{N}(\bm{0},\bm{I})$, and $\bm{X}_{t}$ is the noisy API representation at step $t$.

Let $\bm{d}_t$ denote the learnable timestep embedding.
Before concatenation, $\bm{d}_t$ is broadcast to all API rows.
The denoising network predicts the added noise from
$\bm{X}_t$ and $\bm{d}_t$ as:
\begin{equation}\scalebox{0.91}{$
\hat{\bm{\epsilon}}_{\theta}(\bm{X}_t,t)
=
\operatorname{SiLU}\!\left(
[\bm{X}_t\|\bm{d}_t]
\bm{W}_1^{\mathrm{D}}
+
\bm{\eta}_1^{\mathrm{D}}
\right)
\bm{W}_2^{\mathrm{D}}
+
\bm{\eta}_2^{\mathrm{D}},
$}\end{equation}
where $\|$ denotes concatenation, and
$\theta$ denotes all learnable parameters of the denoising network.

During training, the diffusion loss minimizes the mean squared error between the sampled and predicted noise:
\begin{equation}
\mathcal{L}_{\mathrm{Diff}}
=
\mathbb{E}_{t,\bm{\epsilon}}
\left[
\left\|
\bm{\epsilon}
-
\hat{\bm{\epsilon}}_{\theta}(\bm{X}_{t},t)
\right\|^{2}
\right],
\end{equation}
where $t$ is uniformly sampled from $\{1,2,\ldots,T\}$. By learning to predict noise at diffusion steps, the model learns to recover stable API representations from perturbed states.

To obtain the API final representation during both training and evaluation, we first apply the forward diffusion process to
$\bm{X}_0$ at a predefined refinement step
$\hat{T}\in\{1,2,\ldots,T\}$, obtaining $\bm{X}_{\hat{T}}$.
We then initialize the reverse denoising process with
$\bm{Z}_{\hat{T}}=\bm{X}_{\hat{T}}$. The reverse mean and posterior variance are:
\begin{equation}\scalebox{0.90}{$
\begin{aligned}
\bm{\mu}_{\theta}(\bm{Z}_{t},t)
&=
\frac{1}{\sqrt{\alpha_t}}
\left(
\bm{Z}_{t}
-
\frac{\beta_t}{\sqrt{1-\bar{\alpha}_t}}
\hat{\bm{\epsilon}}_{\theta}(\bm{Z}_{t},t)
\right),
1\leq t\leq \hat{T}
\\
\tilde{\beta}_{t}
&=
\beta_t
\frac{1-\bar{\alpha}_{t-1}}
{1-\bar{\alpha}_{t}},
\qquad
2\leq t\leq \hat{T}.
\end{aligned}
$}\end{equation}

The reverse sampling process is:
\begin{equation}
\bm{Z}_{t-1}
=
\bm{\mu}_{\theta}(\bm{Z}_{t},t)
+
\sqrt{\tilde{\beta}_{t}}\bm{\xi},
\qquad 
2\leq t\leq \hat{T},
\end{equation}
where $\bm{\xi}\sim\mathcal{N}(\bm{0},\bm{I})$. No additional noise is added at the final step, and the API final representation is:
\begin{equation}
\bm{E}^\mathrm{Fin,A}
=
\bm{\mu}_{\theta}(\bm{Z}_{1},1).
\end{equation}

\subsubsection{Prediction}

Given the mashup final representation $\bm{E}^\mathrm{Fin,M}$ and the API final representation $\bm{E}^\mathrm{Fin,A}$, the matching score between mashup $m_j$ and API $a_i$ is:
\begin{equation}
\hat{y}_{ji}
=
\left(\bm{e}_{j}^{\mathrm{Fin,M}}\right)^{\top}
\bm{e}_{i}^{\mathrm{Fin,A}},
\end{equation}
where $\bm{e}_{j}^{\mathrm{Fin,M}},\bm{e}_{i}^{\mathrm{Fin,A}}
\in\mathbb{R}^{d}$ are the final representations of mashup
$m_j$ and API $a_i$, respectively.

For each observed interaction $(m_j,a_i)$, an unobserved API $a_r$ is sampled as a negative instance, forming the triplet set:
\begin{equation}
\mathcal{T}
=
\{(j,i,r)\mid R_{ji}=1,\ R_{jr}=0\}.
\end{equation}

The recommendation task is optimized using the Bayesian Personalized Ranking loss~\cite{BPR}:
\begin{equation}\scalebox{1}{$
\mathcal{L}_{\mathrm{Rec}}
=
-
\sum_{(j,i,r)\in\mathcal{T}}
\log
\sigma
\left(
\hat{y}_{ji}
-
\hat{y}_{jr}
\right)
,
$}\end{equation}
where $\sigma$ is the sigmoid function.

The overall objective combines the recommendation, API contrastive,
mashup contrastive, vector quantization, and diffusion losses. Let
$\mathcal{L}_{1}=\mathcal{L}_{\mathrm{VQ}}$,
$\mathcal{L}_{2}=\mathcal{L}_{\mathrm{CL}}^{\mathrm{M}}$,
$\mathcal{L}_{3}=\mathcal{L}_{\mathrm{CL}}^{\mathrm{A}}$,
$\mathcal{L}_{4}=\mathcal{L}_{\mathrm{Diff}}$, and
$\mathcal{L}_{5}=\mathcal{L}_{\mathrm{Rec}}$.
Since these losses differ in scale and optimization dynamics,
fixed weights may cause some objectives to dominate the optimization
process. We therefore adopt uncertainty-based adaptive weighting~\cite{uncertainty}:
\begin{equation}
\mathcal{L}
=
\sum_{h=1}^{5}
\left[
\frac{1}{2}
\exp(-\gamma_h)
\mathcal{L}_{h}
+
\frac{1}{2}
\gamma_h
\right],
\end{equation}
where $\gamma_h$ is the learnable log-variance parameter.

Finally, the Top-$K$ API list
$\mathcal{R}_{j}^{K}
=
\operatorname{TopK}_{a_i\in\mathcal{A}}\hat{y}_{ji}$
for mashup $m_j$ is used to calculate the evaluation metrics.

\section{Experiments}

\begin{table*}[t]
\centering
\small

\begin{tabular*}{\textwidth}{@{\extracolsep{\fill}}lcccccccc}
  \toprule
  Method & R@5 & N@5 & R@10 & N@10 & R@15 & N@15 & R@20 & N@20 \\
  \midrule
  LightGCN (SIGIR 2020)
  & 0.3482 & 0.2702 & 0.3980 & 0.2872
  & 0.4340 & 0.2972 & 0.4522 & 0.3017 \\

  WSRec (TSC 2011)
  & 0.4304 & 0.3562 & 0.5078 & 0.3827
  & 0.5537 & 0.3956 & 0.5842 & 0.4033 \\

  AdaFlow (TSC 2025)
  & 0.4624 & 0.3872 & 0.5435 & 0.4147
  & 0.5913 & 0.4279 & 0.6209 & 0.4353 \\

  JMF-SS (CSCWD 2024)
  & 0.4708 & 0.3824 & 0.5660 & 0.4149
  & 0.6255 & 0.4312 & 0.6494 & 0.4373 \\

  CVH-REC (TSE 2026)
  & 0.5677 & 0.4924 & 0.6450 & 0.5186
  & 0.6802 & 0.5288 & 0.7069 & 0.5354 \\

  MTFM (TSC 2022)
  & 0.6676 & 0.5991 & 0.7251 & 0.6186
  & 0.7522 & 0.6261 & 0.7701 & 0.6304 \\

  LACL (TSC 2026)
  & \underline{0.6860} & \underline{0.6144}
  & \underline{0.7502} & \underline{0.6362}
  & \underline{0.7736} & \underline{0.6426}
  & \underline{0.7912} & \underline{0.6470} \\
  \midrule
  LeadRec
  & \textbf{0.7244}
  & \textbf{0.6455}
  & \textbf{0.7728}
  & \textbf{0.6636}
  & \textbf{0.8079}
  & \textbf{0.6712}
  & \textbf{0.8239}
  & \textbf{0.6759} \\
  \bottomrule
\end{tabular*}

\begin{minipage}{\textwidth}
All results are averaged over ten runs with different
random seeds. The best and second-best results are highlighted in bold
and underlined, respectively.
\end{minipage}
\caption{Comparison of different API recommendation methods on the ProgrammableWeb dataset in terms of mean Recall@$K$ and NDCG@$K$.}
\label{tab:overall}
\end{table*}

\subsection{Dataset}

Following previous studies~\cite{LACL,MTFM}, we use the ProgrammableWeb dataset containing mashup and API metadata and historical invocation records. The name, category, and textual description of each mashup or API are used as textual attributes. After removing APIs without valid invocation or metadata records, the dataset contains 6,206 mashups, 940 APIs, and 9,302 interactions. The individual interactions are randomly divided into training, validation, and test sets at a ratio of 6:2:2. We evaluate Recall@$K$ and NDCG@$K$ for $K\in\{5,10,15,20\}$. During evaluation, APIs already observed in the available interaction history of each mashup are masked.

\subsection{Baselines}

We compare LeadRec with seven representative baselines. 
\textbf{WSRec}~\cite{WSRec} and \textbf{JMF-SS}~\cite{JMF-SS} represent collaborative filtering and matrix-factorization methods, respectively. 
\textbf{LightGCN}~\cite{LightGCN} models pairwise interactions through graph propagation. 
\textbf{AdaFlow}~\cite{AdaFlow} incorporates service workflows, while \textbf{CVH-REC}~\cite{CVH-REC} performs cross-view hypergraph learning. 
\textbf{MTFM}~\cite{MTFM} incorporates semantic features, and \textbf{LACL}~\cite{LACL} combines LLM-enhanced semantics with contrastive learning. 
All methods use the same training, validation, and test sets, candidate API set, and evaluation metrics.

\subsection{Overall Performance}

Table~\ref{tab:overall} reports the mean performance over ten runs on ProgrammableWeb\footnote{https://github.com/HaobingLiu/LeadRec}. LightGCN obtains the lowest results, with WSRec ranking second to last. Sparse invocation records may limit the collaborative signals available to both methods. AdaFlow and JMF-SS perform better, and JMF-SS outperforms AdaFlow on all four Recall metrics. Workflow modeling and latent factors may help AdaFlow and JMF-SS capture mashup-API compatibility, respectively. CVH-REC outperforms AdaFlow and JMF-SS on all metrics, potentially benefiting from the higher-order relationships captured by its cross-view hypergraphs. MTFM achieves better results than CVH-REC and may benefit from its use of semantic features. LACL is the strongest baseline, possibly due to its combination of LLM-enhanced semantics and contrastive learning. LeadRec outperforms LACL mainly because it captures both substitutable and complementary relationships and refines the API representations.

We further validate the generalization ability of the proposed model on another dataset, MetaTool~\cite{MetaTool}. LeadRec outperforms all baselines, achieving mean Recall@5 and NDCG@5 of 0.8947 and 0.8025 over ten runs. LeadRec also demonstrates scalability for previously unseen mashups. Given a new mashup, LeadRec encodes its metadata with the frozen LLM, and then incorporates it into the mashup-substitute hypergraph according to its cosine similarity to existing mashups. Finally, LeadRec generates the representation of this mashup for ranking candidate APIs.

\subsection{Ablation Study}

To evaluate the contribution of each component, we construct eight variants: w/o LLM, w/o VQ, w/o SH, w/o CH, w/o CL, w/o Diff, w. L2, and w. MLP. Specifically, w/o LLM replaces the LLM representations with Sentence-BERT~\cite{sbert} representations; w/o VQ removes vector quantization; w/o SH and w/o CH remove the substitute hypergraphs and complementary hypergraph, respectively, together with the corresponding contrastive learning; w/o CL removes only the contrastive learning component; w/o Diff removes diffusion refinement; w. L2 removes diffusion refinement and applies an $\ell_2$ penalty to the fused API representations; and w. MLP replaces diffusion refinement with an MLP, which reconstructs the fused API representations from inputs perturbed by Gaussian noise in one forward pass. All variants use the same experimental settings as LeadRec. 

As shown in Table~\ref{tab:ablation}, LeadRec achieves the best results on all metrics. Replacing the LLM causes the largest degradation, demonstrating the importance of LLM-enhanced semantic representations. The performance drop of w/o VQ confirms the effectiveness of discrete semantic prototypes. The lower results of w/o SH, w/o CH, and w/o CL jointly demonstrate the benefits of modeling substitutable and complementary relationships and aligning relational views. LeadRec also outperforms the strongest diffusion control on each metric by 1.14 to 2.07 percentage points. The degradation of w/o Diff and the gains over both alternatives support the contribution of diffusion refinement to recommendation performance.

\subsection{Noise Perturbation Analysis}

\begin{table}[t]
\centering
\small
\begin{tabular}{lcccc}
\toprule
\textbf{Variant} & \textbf{R@5} & \textbf{N@5} & \textbf{R@10} & \textbf{N@10} \\
\midrule
w/o LLM      & 0.6502 & 0.5698 & 0.7019 & 0.5879 \\
w/o VQ       & 0.6832 & 0.6089 & 0.7289 & 0.6246 \\
w/o SH       & 0.6851 & 0.6140 & 0.7275 & 0.6267 \\
w/o CH       & 0.7049 & 0.6296 & 0.7601 & 0.6470 \\
w/o CL       & 0.7113 & 0.6393 & 0.7607 & 0.6551 \\
w/o Diff     & 0.7030 & 0.6268 & 0.7567 & 0.6455 \\
w. L2        & 0.7037 & 0.6300 & 0.7596 & 0.6475 \\
w. MLP       & 0.6983 & 0.6215 & 0.7614 & 0.6467 \\
\midrule
LeadRec      & \textbf{0.7244} & \textbf{0.6455}
             & \textbf{0.7728} & \textbf{0.6636} \\
\bottomrule
\end{tabular}
\caption{Ablation study and diffusion controls on the ProgrammableWeb dataset.}
\label{tab:ablation}
\end{table}

\begin{figure}[t]
    \centering
    \includegraphics[width=\columnwidth]
    {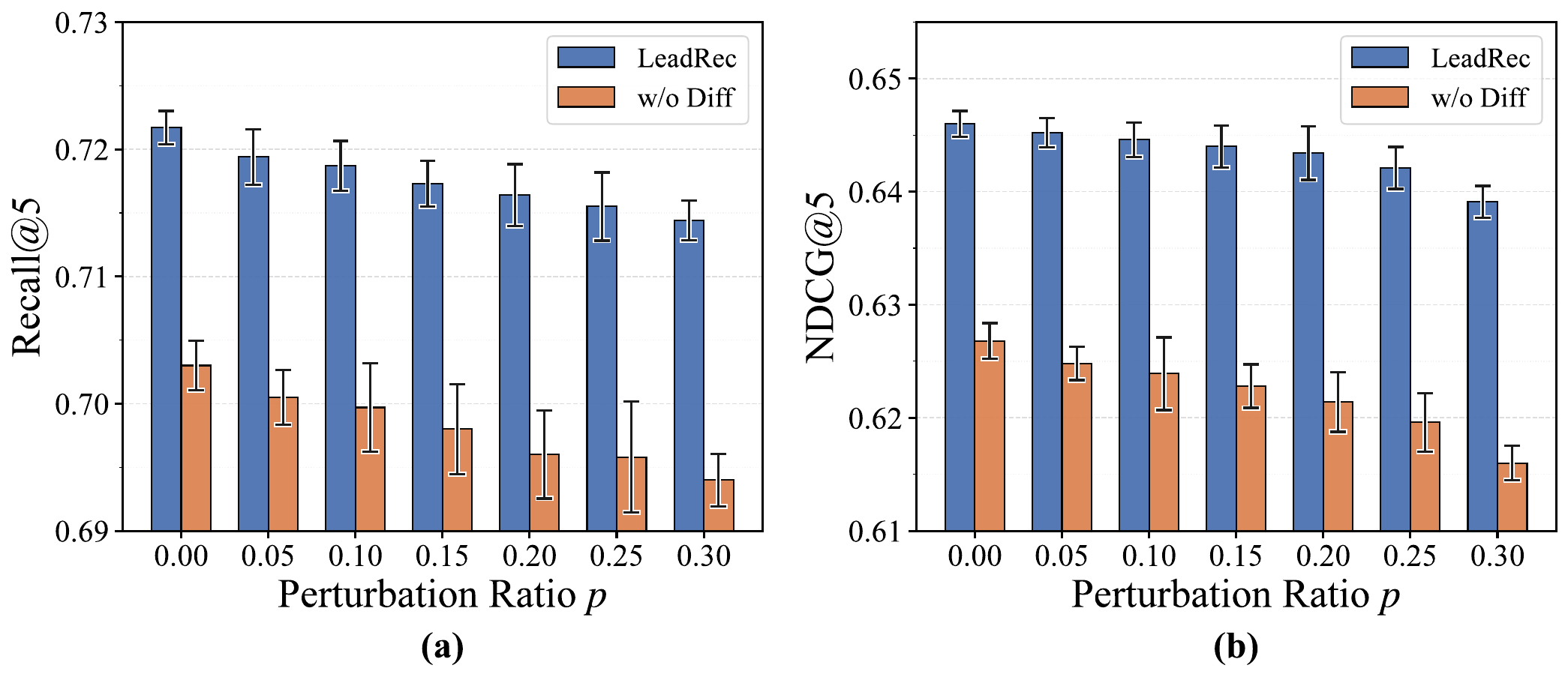}
    \caption{Recommendation performance under different propagation
    perturbation ratios. Bars report the mean results over 10 runs, and
    error bars denote the corresponding standard deviations.}
    \label{fig:propagation_robustness}
\end{figure}

Noise in feature representations may introduce errors into similarity calculation and further affect the hypergraph structures. To examine the effect of diffusion refinement when the propagation structures contain such errors, we perturb the API substitute and complementary hypergraphs by randomly removing a proportion $p$ of existing incidence relations and adding the same number of false relations at originally unconnected positions. Each setting is repeated 10 times, with LeadRec and w/o Diff evaluated on the same perturbed hypergraphs.

As shown in Figure~\ref{fig:propagation_robustness}, three observations can be made. First, although the performance of both methods decreases as $p$ increases, LeadRec consistently outperforms w/o Diff under all perturbation proportions, showing that diffusion refinement remains effective when the hypergraph structures are perturbed. Second, LeadRec shows a smaller performance decline as the perturbation increases, and the gap between the two methods generally becomes larger, indicating that diffusion refinement can reduce the performance loss caused by propagation noise. Third, LeadRec has lower standard deviations in most settings, suggesting that it produces more consistent results across different random perturbations. Overall, these observations show that diffusion refinement can reduce the impact of propagation noise on recommendation performance.

\subsection{Hyperparameter Sensitivity Analysis}

\begin{figure}[t]
    \centering
    \includegraphics[width=\columnwidth]{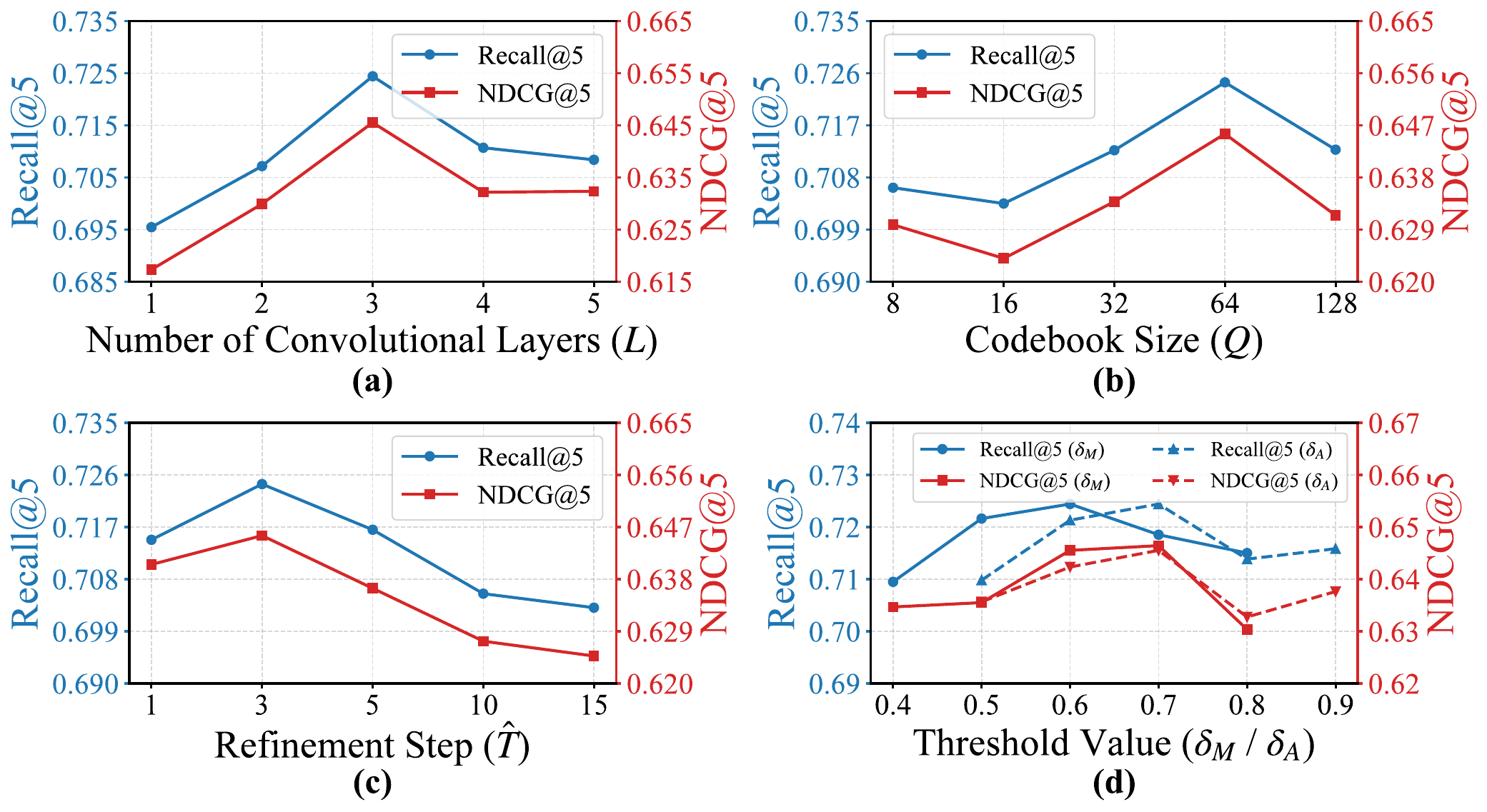}
    \caption{Hyperparameter sensitivity analysis of LeadRec on the ProgrammableWeb dataset in terms of Recall@5 and NDCG@5.}
    \label{fig:hyperparameter}
\end{figure}

We analyze the sensitivity of LeadRec to the number of hypergraph convolution layers $L$, codebook size $Q$, refinement step $\hat{T}$, and similarity thresholds $\delta_{\mathrm{M}}$ and $\delta_{\mathrm{A}}$ on the validation set by varying one hyperparameter at a time while keeping the others fixed; for the two thresholds, one is varied while the other is fixed. As shown in Figure~\ref{fig:hyperparameter}, both Recall@5 and NDCG@5 peak at $L=3$, indicating that three layers effectively capture high-order service relationships, whereas deeper propagation may introduce redundant information and over-smoothing. Performance peaks at $Q=64$; smaller codebooks may provide insufficient semantic prototypes, whereas larger ones may fragment the representation space. For diffusion refinement, $\hat{T}=3$ performs best; fewer steps provide limited robustness enhancement, whereas more steps may perturb useful API semantics. Moderate similarity thresholds balance relation coverage and hypergraph sparsity; accordingly, we set $\delta_{\mathrm{M}}=0.6$ and $\delta_{\mathrm{A}}=0.7$, which yield the best trade-off between Recall@5 and NDCG@5.

For the remaining settings, DeepSeek-7B generates the representations of APIs and mashups; the representation dimension is 256, the InfoNCE temperature is $\tau=0.07$, the vector quantization commitment coefficient is 0.25, and $T=20$ with $\beta_t$ linearly increasing from 0.001 to 0.02. We optimize the model using Adam with an initial learning rate of 0.001 and cosine annealing with warm restarts, using a first restart period of 3,000 epochs, a period multiplier of 1, and a minimum learning rate of 0.0001. Under this optimization setting, training runs for up to 9,000 epochs, with each epoch taking approximately 0.63 seconds. 

\section{Conclusion}

In this paper, we propose an LLM-enhanced multi-hypergraph diffusion network for Web API recommendation. LeadRec projects mashup and API representations into a low-dimensional recommendation space and quantizes API representations into a compact discrete semantic space. It captures substitutable and complementary high-order service relationships through three hypergraphs, aligns different relation views through contrastive learning, and improves the robustness of API representations to noise perturbations through forward diffusion and reverse denoising. We will explore the scalability of LeadRec on larger-scale Web API repositories in the future.

\section{Acknowledgments}
This research is supported in part by the Natural Science Foundation of Shandong Province (ZR2023QF100), the Fundamental Research Funds for the Central Universities (202513026), the National Natural Science Foundation of China (No. 62302469, No. 62676379), the Jinan Municipal Science and Technology Program under the Open Competition Mechanism (202527032), and the Taishan Scholars Program of Shandong Province (No. tsqn202312083).

\bibliography{aaai2027}

@article{SOA_definition,
  author     = {Athman Bouguettaya and
                  Munindar P. Singh and
                  Michael N. Huhns and
                  Quan Z. Sheng and
                  Hai Dong and
                  Qi Yu and
                  Azadeh Ghari Neiat and
                  Sajib Mistry and
                  Boualem Benatallah and
                  Brahim Medjahed and
                  Mourad Ouzzani and
                  Fabio Casati and
                  Xumin Liu and
                  Hongbing Wang and
                  Dimitrios Georgakopoulos and
                  Liang Chen and
                  Surya Nepal and
                  Zaki Malik and
                  Abdelkarim Erradi and
                  Yan Wang and
                  M. Brian Blake and
                  Schahram Dustdar and
                  Frank Leymann and
                  Michael P. Papazoglou},
  title      = {{A Service Computing Manifesto: The Next 10 Years}},
  journal    = {Communications of the ACM},
  volume     = {60},
  number     = {4},
  pages      = {64--72},
  year       = {2017}
}

@article{SOA2API,
  author     = {Wei Tan and
                  Yushun Fan and
                  Ahmed Ghoneim and
                  M. Anwar Hossain and
                  Schahram Dustdar},
  title      = {{From the Service-Oriented Architecture to the Web API Economy}},
  journal    = {IEEE Internet Computing},
  volume     = {20},
  number     = {4},
  pages      = {64--68},
  year       = {2016}
}

@inproceedings{ProgrammableWeb_24000,
  author     = {Andro{\v{c}}ec, Darko},
  title      = {{Trends in Web APIs Classification, Selection, and Composition}},
  booktitle  = {International Conference on Electrical, Computer and Energy Technologies},
  pages      = {1--5},
  year       = {2021}
}

@inproceedings{WT-LDA,
  author     = {Liang Chen and
                  Yilun Wang and
                  Qi Yu and
                  Zibin Zheng and
                  Jian Wu},
  title      = {{WT-LDA: User Tagging Augmented LDA for Web Service Clustering}},
  booktitle  = {International Conference on Service-Oriented Computing},
  pages      = {162--176},
  year       = {2013}
}

@article{WSRec,
  author     = {Zibin Zheng and
                  Hao Ma and
                  Michael R. Lyu and
                  Irwin King},
  title      = {{QoS-Aware Web Service Recommendation by Collaborative Filtering}},
  journal    = {TSC},
  volume     = {4},
  number     = {2},
  pages      = {140--152},
  year       = {2011}
}

@inproceedings{JMF-SS,
  author     = {Lihong Zhang and
                  Jing He and
                  Yamei Nie and
                  Xiaokang Zhou and
                  Qiqi Chen and
                  Guosheng Kang},
  title      = {{JMF-SS: Joint Matrix Factorization for Web API Recommendation with Mashup-Mashup Similarities and API-API Similarities}},
  booktitle  = {International Conference on Computer Supported Cooperative Work in Design},
  pages      = {1219--1224},
  year       = {2024}
}

@article{FC-LSTM,
  author     = {Min Shi and
                  Yufei Tang and
                  Jianxun Liu},
  title      = {{Functional and Contextual Attention-Based LSTM for Service Recommendation in Mashup Creation}},
  journal    = {TPDS},
  volume     = {30},
  number     = {5},
  pages      = {1077--1090},
  year       = {2019}
}

@article{WARBERT,
  author     = {Zishuo Xu and
                  Yuhong Gu and
                  Dezhong Yao},
  title      = {{WARBERT: A Hierarchical BERT-Based Model for Web API Recommendation}},
  journal    = {TSC},
  volume     = {19},
  number     = {3},
  pages      = {2591--2604},
  year       = {2026}
}

@article{DySR,
  author     = {Mingyi Liu and
                  Zhiying Tu and
                  Hanchuan Xu and
                  Xiaofei Xu and
                  Zhongjie Wang},
  title      = {{DySR: A Dynamic Graph Neural Network Based Service Bundle Recommendation Model for Mashup Creation}},
  journal    = {TSC},
  volume     = {16},
  number     = {4},
  pages      = {2592--2605},
  year       = {2023}
}

@inproceedings{MTAR,
  author     = {Xin Zheng and
                  Guiling Wang and
                  Yuqi Zhang and
                  Boyang Han and
                  Jian Yu},
  title      = {{Motif-Based Linearizing Graph Transformer for Web API Recommendation}},
  booktitle  = {International Conference on Service-Oriented Computing},
  pages      = {138--145},
  year       = {2024}
}

@inproceedings{MRHN,
  author     = {Gang Xiao and
                  Jiahuan Fei and
                  Dongliu Li and
                  Cece Wang and
                  Zhenbo Cheng and
                  Jiawei Lu},
  title      = {{MRHN: Hypergraph Convolutional Network for Web API Recommendation}},
  booktitle  = {IEEE International Conference on Information Reuse and Integration for Data Science},
  pages      = {179--184},
  year       = {2023}
}

@article{R2API,
  author     = {Yihui Wang and
                  Xinrou Kang and
                  Xun Li and
                  Shanquan Gao},
  title      = {{R2API: A Novel Method for Web API Recommendation by Using HGNNs with Multi-Task Learning}},
  journal    = {TSE},
  volume     = {51},
  number     = {9},
  pages      = {2549--2565},
  year       = {2025}
}

@article{CVH-REC,
  author     = {Shanquan Gao and
                  Yihui Wang and
                  Zhenwei Ou},
  title      = {{CVH-REC: A Novel Method for Web API Recommendation Based on Cross-View HGNNs}},
  journal    = {TSE},
  volume     = {52},
  number     = {4},
  pages      = {1446--1461},
  year       = {2026}
}

@article{LLM_survey,
  author     = {Likang Wu and
                  Zhi Zheng and
                  Zhaopeng Qiu and
                  Hao Wang and
                  Hongchao Gu and
                  Tingjia Shen and
                  Chuan Qin and
                  Chen Zhu and
                  Hengshu Zhu and
                  Qi Liu and
                  Hui Xiong and
                  Enhong Chen},
  title      = {{A Survey on Large Language Models for Recommendation}},
  journal    = {WWWJ},
  volume     = {27},
  number     = {5},
  pages      = {60},
  year       = {2024}
}

@inproceedings{SAID,
  author     = {Jun Hu and
                  Wenwen Xia and
                  Xiaolu Zhang and
                  Chilin Fu and
                  Weichang Wu and
                  Zhaoxin Huan and
                  Ang Li and
                  Zuoli Tang and
                  Jun Zhou},
  title      = {{Enhancing Sequential Recommendation via LLM-Based Semantic Embedding Learning}},
  booktitle  = {WWW Companion},
  pages      = {103--111},
  year       = {2024}
}

@inproceedings{KAR,
  author     = {Yunjia Xi and
                  Weiwen Liu and
                  Jianghao Lin and
                  Xiaoling Cai and
                  Hong Zhu and
                  Jieming Zhu and
                  Bo Chen and
                  Ruiming Tang and
                  Weinan Zhang and
                  Yong Yu},
  title      = {{Towards Open-World Recommendation with Knowledge Augmentation from Large Language Models}},
  booktitle  = {RecSys},
  pages      = {12--22},
  year       = {2024}
}

@article{Collm,
  author     = {Yang Zhang and
                  Fuli Feng and
                  Jizhi Zhang and
                  Keqin Bao and
                  Qifan Wang and
                  Xiangnan He},
  title      = {{CoLLM: Integrating Collaborative Embeddings into Large Language Models for Recommendation}},
  journal    = {TKDE},
  volume     = {37},
  number     = {5},
  pages      = {2329--2340},
  year       = {2025}
}

@inproceedings{Llmemb,
  author     = {Qidong Liu and
                  Xian Wu and
                  Wanyu Wang and
                  Yejing Wang and
                  Yuanshao Zhu and
                  Xiangyu Zhao and
                  Feng Tian and
                  Yefeng Zheng},
  title      = {{LLMEmb: Large Language Model Can Be a Good Embedding Generator for Sequential Recommendation}},
  booktitle  = {AAAI},
  pages      = {12183--12191},
  year       = {2025}
}

@inproceedings{ThinkRec,
  author     = {Qihang Yu and
                  Kairui Fu and
                  Zheqi Lv and
                  Shengyu Zhang and
                  Xinhui Wu and
                  Chen Lin and
                  Feng Wei and
                  Bo Zheng and
                  Fei Wu},
  title      = {{ThinkRec: Thinking-Based Recommendation via LLM}},
  booktitle  = {WWW},
  pages      = {5698--5709},
  year       = {2026}
}

@article{Mllm4rec,
  author     = {Yuxiang Wang and
                  Xin Shi and
                  Xueqing Zhao},
  title      = {{MLLM4Rec: Multimodal Information Enhancing LLM for Sequential Recommendation}},
  journal    = {JIIS},
  volume     = {63},
  number     = {3},
  pages      = {745--761},
  year       = {2025}
}

@inproceedings{Llminit,
  author     = {Weizhi Zhang and
                  Liangwei Yang and
                  Wooseong Yang and
                  Henry Peng Zou and
                  Yuqing Liu and
                  Ke Xu and
                  Sourav Medya and
                  Philip S. Yu},
  title      = {{LLMInit: A Free Lunch from Large Language Models for Selective Initialization of Recommendation}},
  booktitle  = {EMNLP},
  pages      = {2016--2024},
  year       = {2025}
}

@inproceedings{MINT,
  author     = {Sheshera Mysore and
                  Andrew McCallum and
                  Hamed Zamani},
  title      = {{Large Language Model Augmented Narrative Driven Recommendations}},
  booktitle  = {RecSys},
  pages      = {777--783},
  year       = {2023}
}

@inproceedings{anisotropy,
  author     = {Kawin Ethayarajh},
  title      = {{How Contextual Are Contextualized Word Representations? Comparing the Geometry of BERT, ELMo, and GPT-2 Embeddings}},
  booktitle  = {EMNLP-IJCNLP},
  pages      = {55--65},
  year       = {2019}
}

@inproceedings{LightGCN,
  author     = {Xiangnan He and
                  Kuan Deng and
                  Xiang Wang and
                  Yan Li and
                  Yong{-}Dong Zhang and
                  Meng Wang},
  title      = {{LightGCN: Simplifying and Powering Graph Convolution Network for Recommendation}},
  booktitle  = {SIGIR},
  pages      = {639--648},
  year       = {2020}
}

@article{MTFM,
  author     = {Hao Wu and
                  Yunhao Duan and
                  Kun Yue and
                  Lei Zhang},
  title      = {{Mashup-Oriented Web API Recommendation via Multi-Model Fusion and Multi-Task Learning}},
  journal    = {TSC},
  volume     = {15},
  number     = {6},
  pages      = {3330--3343},
  year       = {2022}
}

@article{AdaFlow,
  author     = {Mingyi Liu and
                  Gensheng Wu and
                  Hanchuan Xu and
                  Jian Wang and
                  Xiaofei Xu and
                  Zhongjie Wang},
  title      = {{AdaFlow: Learning and Utilizing Workflows for Enhanced Service Recommendation in Dynamic Environments}},
  journal    = {TSC},
  volume     = {18},
  number     = {2},
  pages      = {572--585},
  year       = {2025}
}

@article{LACL,
  author     = {Kaipu Sun and
                  Wen Tang and
                  Yechen Jin and
                  Meng Xi and
                  Jiacheng Pan and
                  Ying Li and
                  Jianwei Yin},
  title      = {{LACL: Overcoming Semantic Sparsity in Mashup Development via LLM-Enhanced Service Bundle Recommendation}},
  journal    = {TSC},
  volume     = {19},
  number     = {2},
  pages      = {1321--1334},
  year       = {2026}
}

@inproceedings{DUET,
  author     = {Yue Chen and
                  Yifei Sun and
                  Lu Wang and
                  Fangkai Yang and
                  Pu Zhao and
                  Minjie Hong and
                  Yifei Dong and
                  Minghua He and
                  Nan Hu and
                  Jianjin Zhang and
                  Zhiwei Dai and
                  Yuefeng Zhan and
                  Weihao Han and
                  Hao Sun and
                  Qingwei Lin and
                  Weiwei Deng and
                  Feng Sun and
                  Qi Zhang and
                  Saravan Rajmohan and
                  Dongmei Zhang},
  title      = {{DUET: Joint Exploration of User-Item Profiles in Recommendation System}},
  booktitle  = {Findings of ACL},
  pages      = {21392--21406},
  year       = {2026}
}

@inproceedings{uncertainty,
  author     = {Alex Kendall and
                  Yarin Gal and
                  Roberto Cipolla},
  title      = {{Multi-Task Learning Using Uncertainty to Weigh Losses for Scene Geometry and Semantics}},
  booktitle  = {CVPR},
  pages      = {7482--7491},
  year       = {2018}
}

@article{STE,
  author     = {Yoshua Bengio and
                  Nicholas L{\'{e}}onard and
                  Aaron C. Courville},
  title      = {{Estimating or Propagating Gradients through Stochastic Neurons for Conditional Computation}},
  journal    = {arXiv preprint arXiv:1308.3432},
  year       = {2013}
}

@article{InfoNCE,
  author     = {A{\"{a}}ron van den Oord and
                  Yazhe Li and
                  Oriol Vinyals},
  title      = {{Representation Learning with Contrastive Predictive Coding}},
  journal    = {arXiv preprint arXiv:1807.03748},
  year       = {2018}
}

@inproceedings{DDPM,
  author     = {Jonathan Ho and
                  Ajay Jain and
                  Pieter Abbeel},
  title      = {{Denoising Diffusion Probabilistic Models}},
  booktitle  = {NeurIPS},
  volume     = {33},
  pages      = {6840--6851},
  year       = {2020}
}

@inproceedings{BPR,
  author     = {Steffen Rendle and
                  Christoph Freudenthaler and
                  Zeno Gantner and
                  Lars Schmidt{-}Thieme},
  title      = {{BPR: Bayesian Personalized Ranking from Implicit Feedback}},
  booktitle  = {UAI},
  pages      = {452--461},
  year       = {2009}
}

@inproceedings{sbert,
  author     = {Nils Reimers and
                  Iryna Gurevych},
  title      = {{Sentence-BERT: Sentence Embeddings Using Siamese BERT-Networks}},
  booktitle  = {EMNLP-IJCNLP},
  pages      = {3982--3992},
  year       = {2019}
}

@article{MTCCM,
  author  = {Kezhou Chen and
             Hongbin Zhang and
             Zhengming Chen and
             Lianglun Cheng and
             Xu Lu},
  title   = {{{MTCCM:} {A} Multi-Task Conflict Control Model for Web {API}
             Recommendation with Semantic Enhancement}},
  journal = {Applied Soft Computing},
  volume  = {192},
  pages   = {114749},
  year    = {2026}
}

@article{WAR,
  author  = {Zishuo Xu and
             Dezhong Yao and
             Yao Wan},
  title   = {{{WAR-Re:} Web {API} Recommendation with Semantic Reasoning}},
  journal = {arXiv preprint arXiv:2511.05820},
  year    = {2025}
}

@inproceedings{MetaTool,
  author     = {Yue Huang and
                Jiawen Shi and
                Yuan Li and
                Chenrui Fan and
                Siyuan Wu and
                Qihui Zhang and
                Yixin Liu and
                Pan Zhou and
                Yao Wan and
                Neil Zhenqiang Gong and
                Lichao Sun},
  title      = {{MetaTool Benchmark for Large Language Models: Deciding Whether to Use Tools and Which to Use}},
  booktitle  = {ICLR},
  year       = {2024}
}

@article{LiuZWDYT23,
  author       = {Haobing Liu and
                  Yanmin Zhu and
                  Chunyang Wang and
                  Jianyu Ding and
                  Jiadi Yu and
                  Feilong Tang},
  title        = {Incorporating Heterogeneous User Behaviors and Social Influences for Predictive Analysis},
  journal      = {TBD},
  volume       = {9},
  number       = {2},
  pages        = {716--732},
  year         = {2023}
}


\appendix

\section{Appendix}

\subsection{Main Notations}
To improve the clarity and readability of the paper and facilitate reference to the mathematical formulations, we summarize the main notations used throughout the paper in Table~\ref{tab:notation}.

\begin{table}[ht]
\centering
{\small
\begin{tabular}{@{}p{0.38\columnwidth}p{0.54\columnwidth}@{}}
\toprule
\textbf{Notation} & \textbf{Name} \\
\midrule

$\mathcal{M},\mathcal{A}$
& Mashup and API Sets \\

$m_j,a_i$
& Mashup and API \\

$\bm{R}$
& Historical Mashup-API Invocation Matrix \\

$\bm{s}_j^{\mathrm{M}},\bm{s}_i^{\mathrm{A}}$
& Mashup and API Initial Representations \\

$\mathcal{G}^{\mathrm{Sub,A}},
 \mathcal{G}^{\mathrm{Sub,M}},
 \mathcal{G}^{\mathrm{Com,A}}$
& API Substitute, Mashup Substitute, and Complementary Hypergraphs \\

$\bm{G}^{\mathrm{Sub,A}},
 \bm{G}^{\mathrm{Sub,M}},
 \bm{G}^{\mathrm{Com,A}}$
& Corresponding Propagation Matrices \\

$\bm{q}_i^{\mathrm{A}}$
& API Quantized Representation \\

$\bm{E}^{\mathrm{M}},\bm{E}^{\mathrm{A}}$
& Mashup and API Semantic Representation Matrices \\

$\bm{E}^{\mathrm{Sub,A}}$
& API Substitute-Aware Representation \\

$\bm{E}^{\mathrm{Com,A}}$
& API Complementary-Aware Representation \\

$\bm{E}^{\mathrm{H}}$
& Hyperedge Representation \\

$\bm{E}^{\mathrm{Fus,A}}$
& API Fused Representation \\

$\bm{X}_{t}$
& Noisy API Representation \\

$\bm{E}^{\mathrm{Fin,M}},\bm{E}^{\mathrm{Fin,A}}$
& Mashup and API Final Representations \\

$\hat{y}_{ji}$
& Mashup-API Matching Score \\

\bottomrule
\end{tabular}
}
\caption{Main notations.}
\label{tab:notation}
\end{table}

\subsection{Algorithm Pseudocode}

Algorithm~\ref{alg:leadrec} summarizes the overall training and inference procedure of LeadRec using the notation defined in the main paper.

\begin{algorithm}[!th]
\caption{Training and Inference Procedure of LeadRec}
\label{alg:leadrec}
\begin{algorithmic}[1]

\Require Mashup set $\mathcal{M}$, API set $\mathcal{A}$,
training invocation matrix $\bm{R}$, and model hyperparameters
\Ensure Top-$K$ API recommendation lists
$\{\mathcal{R}_j^K\}_{j=1}^{|\mathcal{M}|}$

\State Extract and center the frozen LLM representations to obtain
${\bm{s}}_j^{\mathrm{M}}$ and
${\bm{s}}_i^{\mathrm{A}}$

\State Construct the fixed propagation matrices
$\bm{G}^{\mathrm{Sub,A}}$,
$\bm{G}^{\mathrm{Sub,M}}$, and
$\bm{G}^{\mathrm{Com,A}}$

\For{each training epoch}

    \State
    \textbf{\# (a) LLM-Enhanced Vector-Quantized Representation Generation}

    \State Project the initial representations and apply API-oriented
    vector quantization to construct
    $\bm{E}^{\mathrm{M}}$ and $\bm{E}^{\mathrm{A}}$,
    and compute $\mathcal{L}_{\mathrm{VQ}}$

    \State
    \textbf{\# (b) Multi-View Contrastive Hypergraph Convolution}

    \State Perform $L$-layer propagation on the three hypergraph branches
    and average the node representations to obtain
    $\bm{E}^{\mathrm{Sub,A}}$,
    $\bm{E}^{\mathrm{Fin,M}}$, and
    $\bm{E}^{\mathrm{Com,A}}$

    \State Aggregate the complementary hyperedge representations
    to obtain $\bm{E}^{\mathrm{H}}$

    \State Compute
    $\mathcal{L}_{\mathrm{CL}}^{\mathrm{A}}$ from
    $(\bm{E}^{\mathrm{Com,A}},\bm{E}^{\mathrm{Sub,A}})$
    and $\mathcal{L}_{\mathrm{CL}}^{\mathrm{M}}$ from
    $(\bm{E}^{\mathrm{H}},\bm{E}^{\mathrm{Fin,M}})$

    \State Fuse the API relational views:
    $\bm{E}^{\mathrm{Fus,A}}
    \gets
    \bm{E}^{\mathrm{Com,A}}
    +
    \bm{E}^{\mathrm{Sub,A}}$

    \State
    \textbf{\# (c) Diffusion Refinement and Prediction}

    \State Sample $t$ uniformly from $\{1,\ldots,T\}$ and
    $\bm{\epsilon}\sim\mathcal{N}(\bm{0},\bm{I})$

    \State Generate
    $\bm{X}_t
    \gets
    \sqrt{\bar{\alpha}_t}\bm{E}^{\mathrm{Fus,A}}
    +
    \sqrt{1-\bar{\alpha}_t}\bm{\epsilon}$
    and compute $\mathcal{L}_{\mathrm{Diff}}$

    \State Apply forward diffusion at $\hat{T}$ and reverse denoising
    to obtain $\bm{E}^{\mathrm{Fin,A}}$

    \State Sample one unobserved API for each observed interaction
    and compute $\mathcal{L}_{\mathrm{Rec}}$

    \State Set
    $(\mathcal{L}_1,\ldots,\mathcal{L}_5)
    \gets
    (\mathcal{L}_{\mathrm{VQ}},
    \mathcal{L}_{\mathrm{CL}}^{\mathrm{M}},
    \mathcal{L}_{\mathrm{CL}}^{\mathrm{A}},
    \mathcal{L}_{\mathrm{Diff}},
    \mathcal{L}_{\mathrm{Rec}})$

    \State Compute the overall objective:
    $\displaystyle
    \mathcal{L}
    \gets
    \sum_{h=1}^{5}
    \left[
    \frac{1}{2}e^{-\gamma_h}\mathcal{L}_h
    +
    \frac{1}{2}\gamma_h
    \right]$

    \State Update all trainable parameters using Adam

\EndFor

\State Obtain $\bm{E}^{\mathrm{Fin,M}}$ and
$\bm{E}^{\mathrm{Fin,A}}$ using the trained model

\State Compute the matching scores
$\hat{y}_{ji}
\gets
(\bm{e}_j^{\mathrm{Fin,M}})^\top
\bm{e}_i^{\mathrm{Fin,A}}$

\State Mask previously observed APIs and generate
$\mathcal{R}_j^K
\gets
\operatorname{TopK}_{a_i\in\mathcal{A}}\hat{y}_{ji}$
for each evaluated mashup $m_j$

\State \Return
$\{\mathcal{R}_j^K\}_{j=1}^{|\mathcal{M}|}$

\end{algorithmic}
\end{algorithm}

\subsection{Design Rationale}
\label{app:design_rationale}

LeadRec connects semantic adaptation, relational learning, and diffusion refinement through the recommendation objective. Global mean centering mitigates anisotropy in LLM representations, and projection maps them to the recommendation space. The three hypergraphs model API substitutability, mashup substitutability, and API complementarity. The contrastive objectives align the substitute and complementary views of APIs and match each mashup representation with the hyperedge representation of its invoked APIs. Gradients from the recommendation loss pass through reverse denoising, jointly optimizing the encoder and the denoiser.

APIs implement concrete functions that are reused across mashups. API-oriented vector quantization augments the continuous projected representations with shared prototypes for APIs with similar functions. Mashup representations remain continuous to preserve differences in requirements that a finite set of prototypes can obscure.

The fused API representations aggregate signals from the substitute and complementary hypergraphs and can accumulate noise from inaccurate semantic similarities and noisy invocation records. Diffusion refinement is therefore applied after hypergraph convolution. It learns to predict Gaussian noise added to the fused API representations, and the recommendation loss guides denoising to preserve information relevant to API matching. Refining the API candidates limits the cost of reverse denoising to the API side and preserves requirement-specific mashup features. In our experiments, the API-only design matched or outperformed variants that applied vector quantization or diffusion to mashup representations.

\subsection{Computational Complexity}
\label{app:complexity}

Let $N=|\mathcal{M}|+|\mathcal{A}|$ and $D=d_{\mathrm{LLM}}$. Let $s$ and $\ell_{\mathrm{LLM}}$ denote the maximum prompt length and the number of LLM layers, respectively, and let $d_{\mathrm{p}}$ denote the intermediate width of each projection network. We use $d$, $Q$, $L$, and $\hat{T}$ for the recommendation representation dimension, codebook size, number of hypergraph convolution layers, and refinement step, respectively.

The frozen LLM encodes all entities offline at a cost of $\mathcal{O}(N\ell_{\mathrm{LLM}}(sD^2+s^2D))$. The resulting representations are cached. Computing pairwise cosine similarities and forming the fixed propagation matrices once costs $\mathcal{O}(N^2D+N^3)$ in the dense implementation.

In a training forward pass, the two-layer projections cost $\mathcal{O}(Nd_{\mathrm{p}}(D+d))$. When $d_{\mathrm{p}}=\mathcal{O}(D)$, this gives the upper bound $\mathcal{O}(N(D^2+Dd))$. API-oriented vector quantization costs $\mathcal{O}(|\mathcal{A}|Qd)$ for nearest-codeword assignment. Dense propagation across the three hypergraphs and contrastive comparisons over all entities together cost $\mathcal{O}(L(N^2d+Nd^2))$.

Forward diffusion at a given step uses closed-form noise addition at a cost of $\mathcal{O}(|\mathcal{A}|d)$. Computing the diffusion loss at a sampled step costs $\mathcal{O}(|\mathcal{A}|d^2)$, and the $\hat{T}$ reverse denoising steps cost $\mathcal{O}(\hat{T}|\mathcal{A}|d^2)$. Once the final representations are available, scoring all candidate APIs for one mashup costs $\mathcal{O}(|\mathcal{A}|d)$.

\subsection{Additional Experimental Settings}

The name, category, and textual description of each mashup and API are used as textual attributes. APIs that do not appear in any historical invocation record or cannot be matched with the corresponding API metadata are removed.

The textual metadata of each entity is organized using the task-oriented prompt templates defined in the main paper. DeepSeek-7B is used as a frozen semantic encoder, and the hidden state of the last valid token in the final hidden layer is extracted, denoted by $\hat{\bm{s}}_j^{\mathrm{M}}$ for mashup $m_j$ and $\hat{\bm{s}}_i^{\mathrm{A}}$ for API $a_i$. These representations are computed before recommendation training and remain fixed during model optimization. Global mean centering is jointly applied to the mashup and API representations to obtain ${\bm{s}}_j^{\mathrm{M}}$ and ${\bm{s}}_i^{\mathrm{A}}$. The API substitute hypergraph and mashup substitute hypergraph are constructed once from the initial representations, whereas the complementary hypergraph is constructed exclusively from the invocation records in the training set. All three hypergraph structures remain fixed throughout training.

We evaluate recommendation performance using Recall@$K$ and NDCG@$K$, where $K\in\{5,10,15,20\}$. The metrics are calculated for each evaluated mashup and then averaged across all evaluated mashups. During training, each observed training interaction $(m_j,a_i)$ is paired with an unobserved API $a_r$ to construct a triplet $(j,i,r)$ for the Bayesian Personalized Ranking objective. The recommendation loss $\mathcal{L}_{\mathrm{Rec}}$, API-side contrastive loss $\mathcal{L}_{\mathrm{CL}}^{\mathrm{A}}$, mashup-side contrastive loss $\mathcal{L}_{\mathrm{CL}}^{\mathrm{M}}$, vector quantization loss $\mathcal{L}_{\mathrm{VQ}}$, and diffusion loss $\mathcal{L}_{\mathrm{Diff}}$ are combined through uncertainty-based adaptive weighting. All reported results are averaged over ten independent runs with different random seeds.

\subsection{Detailed Descriptions of Baseline Methods}

\begin{itemize}
    \item \textbf{WSRec.} Mashups and APIs are treated as users and items, respectively. WSRec calculates mashup-side and API-side similarities using the Pearson correlation coefficient and aggregates the two types of neighborhood information to produce ranking scores for candidate APIs.

    \item \textbf{JMF-SS.} JMF-SS jointly models the mashup-API interaction matrix and description-derived mashup-mashup and API-API similarity matrices. Shared latent factors across these reconstruction objectives capture historical invocation patterns and semantic relationships for mashup-API matching.

    \item \textbf{LightGCN.} LightGCN models historical mashup-API interactions as a bipartite graph and learns mashup and API representations through linear neighborhood aggregation. The representations obtained from the initial layer and multiple propagation layers are aggregated and optimized using the Bayesian Personalized Ranking objective.

    \item \textbf{AdaFlow.} AdaFlow models latent service workflows and service evolution patterns. Its AdaptiveNN component learns latent service interaction structures according to mashup requirements, and the resulting workflow information is incorporated into a dynamic GNN to learn service evolution representations.

    \item \textbf{CVH-REC.} CVH-REC constructs a global hypergraph over mashups, APIs, tags, and interactions, together with four local sub-hypergraphs from behavioral and semantic similarity views. Multiple HGNN branches learn representations from these views, which are aligned through local and global contrastive objectives.

    \item \textbf{MTFM.} MTFM combines semantic modeling, feature interaction, and multi-task learning for mashup-oriented API recommendation. Mashup category prediction is introduced as an auxiliary task and jointly optimized with API recommendation.

    \item \textbf{LACL.} LACL uses LLM-based semantic imputation and a multi-projection autoencoder to enrich and align mashup and service-bundle representations. It further combines collaborative propagation, dual attention, and contrastive learning, with mashup-service scores evaluated over the candidate API set.
\end{itemize}

\subsection{Additional Ablation Study Details}
\label{app:ablation_details}

\begin{itemize}
    \item \textbf{w/o LLM.} This variant replaces the LLM-generated representations $\hat{\bm{s}}_j^{\mathrm{M}}$ and $\hat{\bm{s}}_i^{\mathrm{A}}$ with Sentence-BERT representations. After global mean centering, the replacement representations are used for both semantic initialization and construction of the API and mashup substitute hypergraphs.

    \item \textbf{w/o VQ.} This variant removes the API codebook, nearest-codeword assignment, straight-through estimator, and the corresponding vector quantization loss $\mathcal{L}_{\mathrm{VQ}}$. The continuous API projected representations are directly used as the API semantic representations $\bm{E}^{\mathrm{A}}$.

    \item \textbf{w/o SH.} This variant removes both the API substitute hypergraph and mashup substitute hypergraph together with their corresponding hypergraph convolution branches. Since the API-side and mashup-side contrastive objectives require $\bm{E}^{\mathrm{Sub,A}}$ and $\bm{E}^{\mathrm{Fin,M}}$, respectively, $\mathcal{L}_{\mathrm{CL}}^{\mathrm{A}}$ and $\mathcal{L}_{\mathrm{CL}}^{\mathrm{M}}$ are also removed.

    \item \textbf{w/o CH.} This variant removes the complementary hypergraph and its hypergraph convolution branch. Since the API-side and mashup-side contrastive objectives require $\bm{E}^{\mathrm{Com,A}}$ and $\bm{E}^{\mathrm{H}}$, respectively, $\mathcal{L}_{\mathrm{CL}}^{\mathrm{A}}$ and $\mathcal{L}_{\mathrm{CL}}^{\mathrm{M}}$ are also removed.

    \item \textbf{w/o CL.} This variant retains the API substitute hypergraph, mashup substitute hypergraph, and complementary hypergraph together with their corresponding hypergraph convolution branches, but removes both the API-side contrastive loss $\mathcal{L}_{\mathrm{CL}}^{\mathrm{A}}$ and mashup-side contrastive loss $\mathcal{L}_{\mathrm{CL}}^{\mathrm{M}}$. 

    \item \textbf{w/o Diff.} This variant removes the diffusion loss $\mathcal{L}_{\mathrm{Diff}}$ and bypasses both forward diffusion and reverse denoising. The API fused representation $\bm{E}^{\mathrm{Fus,A}}$ is directly used for mashup-API matching in place of the API final representation $\bm{E}^{\mathrm{Fin,A}}$.
\end{itemize}

\subsection{Additional Hyperparameter Settings}

The maximum input sequence length for semantic representation extraction is set to 512, and the representations are extracted with a batch size of 8. The projection functions $g_{\mathrm{M}}$ and $g_{\mathrm{A}}$ map the initial representations into a $d=256$-dimensional recommendation space, and the intermediate dimension of each projection network is set to 1,024. The API codebook contains $Q=64$ learnable codewords with the same dimension as the projected API representations. The VQ commitment coefficient is set to $\lambda_{\mathrm{com}}=0.25$.

Each of the three hypergraph convolution branches contains $L=3$ layers with ReLU activation. The representations from the input layer and all $L$ convolution layers are averaged. The similarity thresholds for constructing the mashup substitute hypergraph and API substitute hypergraph are set to $\delta_{\mathrm{M}}=0.6$ and $\delta_{\mathrm{A}}=0.7$, respectively. The temperature parameter used in both the API-side and mashup-side InfoNCE losses is set to $\tau=0.07$.

For diffusion refinement, the total number of diffusion steps is set to $T=20$, and the noise schedule $\beta_t$ increases linearly from 0.001 to 0.02. The predefined refinement step is set to $\hat{T}=3$. The timestep embedding $\bm{d}_t$ has a dimension of 256. The denoising network concatenates the noisy API representation $\bm{X}_t$ with the broadcast timestep embedding $\bm{d}_t$, maps the resulting $2d$-dimensional input into a $3d$-dimensional hidden space, and then projects it back to $d$ dimensions. SiLU activation is applied after the first linear transformation. The model is optimized using Adam with an initial learning rate of 0.001 and cosine annealing with warm restarts, using a first restart period of 3,000 epochs and a period multiplier of 1.

\end{document}